\documentclass[11pt,a4paper]{article}
\usepackage[margin=26mm]{geometry}
\usepackage[T1]{fontenc}
\usepackage{lmodern,amsmath,array,graphicx,booktabs,microtype}
\usepackage[font=small,labelfont=bf]{caption}
\usepackage[round,authoryear]{natbib}
\usepackage{xcolor}
\definecolor{ink}{HTML}{174965}
\usepackage[colorlinks,allcolors=ink]{hyperref}
\hypersetup{pdftitle={Building comorbidity networks using prevalence-preserving null models: the impact of censoring, low co-occurrences, and EHR datasets},pdfauthor={Alessandro Catalano, Simone Incardona, Rosario N. Mantegna}}
\begin{document}
\begin{center}
{\LARGE\bfseries Building comorbidity networks using prevalence-preserving null models: the impact of censoring, low co-occurrences, and EHR datasets\par}
\vspace{1em}
{\large Alessandro Catalano$^{1}$, Simone Incardona$^{2,3}$ and Rosario N. Mantegna$^{3,4,*}$\par}
\vspace{.7em}
\small
$^{1}$Department of Physics and Astronomy “Ettore Majorana”, University of Catania, Catania, Italy\\
$^{2}$Department of Health Promotion, Maternal and Infant Care, Internal Medicine and Medical Specialties (PROMISE) “G. D’Alessandro”, University of Palermo, Palermo, Italy\\
$^{3}$Department of Physics and Chemistry “Emilio Segrè”, University of Palermo, Palermo, Italy\\
$^{4}$Complexity Science Hub, Vienna, Austria\\[4pt]
$^{*}$Correspondence: \href{mailto:rosario.mantegna@unipa.it}{rosario.mantegna@unipa.it}
\end{center}

\begin{abstract}
In comorbidity networks, diseases are nodes connected by links representing statistically significant associations at the population level, revealing how conditions within or across organs influence one another.
Building comorbidity networks from electronic health records (EHRs) involves data collection constraints and methodological choices.
Here, we study how censoring, low co-occurrences, and data collection shape comorbidity networks under null models that preserve disease prevalence, accounting for common and less common diagnoses.
We compare two statistical tests for the same null hypothesis of independence: an asymptotic Wald test on the odds ratio and a one-sided hypergeometric (Fisher's exact) test on co-occurrence counts.
To examine how these two tests behave under different data collection procedures, we apply them to three hospital datasets that differ in size, recording rules, and coding for a cohort of patients aged 60–69 years. Specifically, we use privacy-censored 2x2 tables from Austria (ICD-10, without any single patient information) alongside two patient-level sources: MIMIC-IV (Beth Israel Deaconess Medical Center, Boston; ICD-10) and DARE (University of Palermo hospital, Italy; ICD-9).
Cohort size sets the minimum prevalence, whereas privacy constraints determine the minimum co-occurrence for each disease pair. Comparing the two tests, we show that they progressively converge for large co-occurrences but diverge at low counts, down to a single patient. Moreover, mandatory coding rules such as dagger–asterisk pairings generate zero cells in $2\times 2$ tables that the two tests treat differently.
By showing how data constraints and methodological choices affect inferential outcomes, these findings encourage epidemiologists and network scientists to interpret comorbidity networks more critically and make network construction  from EHR data more transparent.

\end{abstract}
\section{Introduction}

Multimorbidity, meaning two or more chronic conditions in the same person, is now the norm rather than the exception in ageing populations. Multimorbidity rises steeply after the age of 60 \cite{marengoni2011aging,barnett2012epidemiology}. Diseases do not accumulate independently in a patient. They cluster in patterns that reflect shared risk factors, common pathophysiological mechanisms, and the effects of one condition or its treatment on another. Understanding these patterns is essential for prevention and clinical management, and for planning health services in societies where a growing share of patients carry several diseases at once.

Network science offers a natural framework for studying these patterns. In a comorbidity network, diseases are nodes, and two diseases are linked when they occur together in patients more often than expected by chance. Following the seminal work of \cite{hidalgo2009dynamic}, who built a phenotypic disease network from the Medicare claims of more than 30 million US patients, comorbidity networks have been derived from claims data, hospital discharge records and national registries. They have been used to quantify disease correlation in a Danish psychiatric hospital \cite{roque2011using}, to describe how comorbidity changes with age and sex \cite{chmiel2014spreading,jeong2017network}, to condense temporal disease trajectories from population-wide registries \cite{jensen2014temporal}, to quantify the risks associated with specific conditions such as diabetes \cite{klimek2015quantification}, to identify multimorbidity patterns that precede cardiovascular mortality \cite{haug2020high}, to explore multimorbidity profiles in a comparative study of China and the United Kingdom \cite{bao2023exploring}, to study comorbidities in patients with unruptured intracranial aneurysms \cite{kivelev2024complex}, and to build large scale 4-digit level comorbidity networks in the Finnish population \cite{crisafulli2026large}. These studies belong to the broader programme of network medicine, which views human disease as the result of perturbations in interconnected molecular, cellular and physiological networks \cite{barabasi2011network}. Electronic health records (EHRs) and large administrative databases have made it possible to build such networks for entire populations, and recent releases of aggregated population-wide data and open-access EHR databases have made them reproducible \cite{johnson2023mimic,dervic2025comorbidity}.

Comorbidity networks also offer a population-scale view on network physiology. Network physiology studies how organ systems interact and coordinate their dynamics to produce health, and how breakdowns in these interactions lead to disease \cite{bashan2012network,ivanov2021new}. Clinical diagnoses are potential observable outcomes of such breakdowns. A statistically significant link between two diseases can therefore be read as an indirect trace of coupling between the physiological systems involved, whether this coupling arises through shared mechanisms, common causes or one system's dysfunction affecting another. For this reading to hold, however, the links of a comorbidity network must reflect statistically sound associations between diseases. They should not be by-products of how the network was built or of the data it was built from.

Building a comorbidity network involves a series of methodological choices, which are often taken implicitly and rarely compared. The first is the indicator used to quantify comorbidity. \cite{hidalgo2009dynamic} used two measures, the lift and the $\phi$-correlation, and noted that they are biased in opposite directions: the lift overestimates associations involving rare diseases, whereas the $\phi$-correlation underestimates associations between diseases of very different prevalence. Later studies \cite{fotouhi2018statistical, brunson2020sensitivity, dervic2025comorbidity} have adopted the odds ratio, the  lift, correlation coefficients or the raw co-occurrence, combined with different statistical tests and null models. Some have filtered links with exact tests against a hypergeometric null, following the framework of statistically validated networks \cite{tumminello2011statistically}. Further choices concern how to correct for the large number of tests (one per disease pair), whether to impose a minimum number of co-occurrences, and how to handle sparse contingency tables, in which asymptotic tests such as the Wald test are known to be unreliable \cite{agresti2013categorical}. \cite{fotouhi2018statistical} showed that different statistical methods applied to the same inpatient data can produce markedly different networks. Yet the consequences of these choices are seldom quantified systematically, especially for rare diseases, where the methods are most likely to disagree.

A second, less discussed source of variability lies in the data themselves. The size of the population covered limits the smallest prevalence and the smallest effect that can be detected. Population-wide data are often released only in aggregated form, with small counts suppressed to protect privacy. This fixes the observation window and the stratification, and it removes rare co-occurrences by construction. Patient-level hospital data keep every diagnosis, but they come from a single institution with its own catchment area, specialty mix and referral patterns. In both cases, the diagnoses recorded depend on national coding systems and local coding practices, which affect the accuracy and completeness of EHR-derived data \cite{omalley2005measuring,weiskopf2013methods}. As a result, the comorbidity network obtained from a dataset is necessarily incomplete, and how incomplete it is depends on properties of the data that are independent of the method used to build it.

In this work we investigate these two dimensions on a common case study: patients aged 60--69 years in three datasets with very different characteristics. The Austrian dataset \cite{dervic2025comorbidity} covers the hospital population of an entire small country, but it is available only as aggregated contingency tables with a two-year window and suppression of co-occurrences below six. MIMIC-IV (Medical Information Mart for Intensive Care) \cite{johnson2023mimic} contains patient-level records from a large tertiary hospital serving a metropolitan area of about five million inhabitants. The DARE (Digital Lifelong Prevention Project) dataset \cite{fondazione_dare_en} contains patient-level records from a multi-specialty university hospital in Palermo, Italy, serving a metropolitan area of about one million inhabitants. For each dataset we compare two approaches to building statistically validated comorbidity networks: the odds ratio validated with a Wald test, and the co-occurrence validated with a one-sided Fisher's exact (hypergeometric) test. Since Fisher's exact test is the exact conditional test of the null hypothesis $\mathrm{OR}=1$ \cite{agresti2013categorical}, the comparison contrasts an asymptotic and an exact validation of the same null hypothesis, rather than two unrelated measures of comorbidity. We examine how the networks change with the minimum co-occurrence considered, down to a single shared patient where the data allow it.

We show that the two approaches largely agree when only pairs with at least six co-occurrences are considered, with the hypergeometric network almost entirely contained in the odds ratio network. At single-occurrence resolution, however, they diverge sharply: most of the additional links validated by the odds ratio approach are supported by one or a few patients. We also show that the co-occurrence threshold interacts with the correction for multiple testing, and that the size and level of detail of each dataset limit which diseases can appear in the network at all. Finally, we show that some links are imposed by the coding rules of the classification systems rather than reflecting empirical associations, and that the two approaches treat these links in opposite ways.

The paper is organised as follows. Section~2 describes the datasets and methods, Section~3 presents the results, and Section~4 discusses their implications and gives recommendations for building comorbidity networks from EHR data.

\section{Materials and methods}

\subsection{Data sources}

\subsubsection{Austrian population-wide dataset}

We used the publicly available aggregated dataset described by \cite{dervic2025comorbidity}. It is derived from the hospital records of about 8.9 million patients admitted to Austrian hospitals between 1997 and 2014. Diagnoses are coded at the three-character level of ICD-10. The data are distributed as contingency tables of co-occurring diagnoses, stratified by sex, age group and time window, and each time window covers two years. To protect patient privacy, disease pairs that co-occur in fewer than six patients in a given stratum are suppressed. Patient-level records are not available. In this study we used the tables for the time window, 2013--2014 and the 60--69 age group.

\subsubsection{MIMIC-IV}

MIMIC-IV \cite{johnson2023mimic} is a freely accessible database of de-identified electronic health records of patients admitted to Beth Israel Deaconess Medical Center (Boston, MA, USA), a tertiary academic hospital serving a metropolitan area of about five million inhabitants. The data cover admissions from 2008 to 2019. We used version 3.1. Diagnoses were extracted from the \textit{hosp} module (tables \textit{patients}, \textit{admissions} and \textit{diagnoses\_icd}). We did not use ICU-specific data (\textit{icu} module) or data from the separate emergency department module (MIMIC-IV-ED). To de-identify patients, MIMIC-IV shifts all dates into the future, and each patient's true time period is given only as a three-year anchor interval. The age of patient is the age at the last diagnosis and the lookback window goes back starting from the data of the final diagnosis. Diagnoses in MIMIC-IV are coded in ICD-9 or ICD-10 depending on the admission date. However, in the selected time period all diagnosis were done with the ICD-10 coding and therefor no mapping was necessary in our study.

\subsubsection{DARE dataset}

The third dataset was collected within the research project DARE at the School of Medicine of the University of Palermo (Italy). The hospital provides a wide range of medical specialties to a metropolitan area of about one million inhabitants. The dataset contains pseudonymised patient-level records of hospitalisations from 2005 to 2024, with diagnoses coded in ICD-9, as required for Italian hospital discharge records (SDO) and hospital outpatient discharge records (SDAO).

\subsection{Cohort definition and harmonisation}

All analyses were carried out on the cohort of patients aged 60--69 years with age set at the last admission. Males and females were pooled. This choice follows from the aim of covering as many diseases as possible. In the patient-level datasets (DARE and MIMIC-IV), we retained diagnoses down to a single occurrence, so that rare conditions and rare disease pairs could enter the network. At this resolution, a large share of diagnoses and co-occurrences are observed in patients of one sex only. Stratifying by sex would split already sparse counts into two strata and sharply reduce the number of diseases and pairs that can be evaluated. Since the present study investigates methodological constraints rather than sex-specific comorbidity patterns, we pooled both sexes in all three datasets. For the Austrian dataset, the pooled table was obtained by summing the co-occurrence counts of the male and female tables. Because counts below six are suppressed within each stratum, pooled counts for pairs reported in one sex only are lower bounds.

The lookback window was set to ten years for DARE and MIMIC-IV and to two years for the Austrian dataset, which is the only window available in the aggregated tables. Diagnoses were analysed at the three-character level of the respective classification: ICD-9 for DARE, and ICD-10 for MIMIC-IV and the Austrian dataset. A patient was considered to have a disease if the corresponding code was recorded as a primary or secondary diagnoses in at least one hospitalisation within the lookback window.

For DARE and MIMIC-IV, this produces a bipartite patient--disease network, in which a patient is linked to each disease recorded during the lookback window. Projecting this network onto the disease layer gives the projected comorbidity network. In this network, two diseases are linked if at least one patient has both. For the Austrian dataset, the projected network was obtained directly from the contingency tables and contains only pairs with at least six co-occurrences. Table~\ref{tab:datasets} summarises the three datasets.

\subsection{Contingency tables}

For each pair of diseases $(i,j)$ in a cohort of $N$ patients, we built the $2\times 2$ contingency table, where $a$ is the number of patients with both $i$ and $j$ (the co-occurrence), $b$ the number with $i$ but not $j$, $c$ the number with $j$ but not $i$, and $d$ the number with neither. The disease prevalences are $n_i = a+b$ and $n_j = a+c$, and $N = a+b+c+d$. All statistical tests were one-sided and tested only for over-expression (positive association). Under-expression was not investigated.

\subsection{Approach A: odds ratio with Wald test}

The odds ratio is
\begin{equation}
  \mathrm{OR}_{ij} = \frac{a\,d}{b\,c}.
\end{equation}
Its significance was assessed with a Wald test on the logarithm of the OR. The test statistic is
\begin{equation}
  z_{ij} = \frac{\ln \mathrm{OR}_{ij}}{\mathrm{SE}}, \qquad
  \mathrm{SE} = \sqrt{\frac{1}{a} + \frac{1}{b} + \frac{1}{c} + \frac{1}{d}},
\end{equation}
and the one-sided $p$-value is $p_{ij} = 1-\Phi(z_{ij})$, where $\Phi$ is the standard normal cumulative distribution function. When a cell of the table is zero, the OR or its standard error positively diverges. We treated these pairs as indeterminate and did not validate them. No continuity correction (e.g., Haldane--Anscombe) was applied.

\subsection{Approach B: co-occurrence with the hypergeometric test}

Under the null hypothesis that diseases $i$ and $j$ can be diagnosed to patients independently, given their prevalences, the number of co-occurrences $X$ follows a hypergeometric distribution. The $p$-value of the observed co-occurrence $a$ is
\begin{equation}
  p_{ij} = P(X \ge a) = \sum_{x=a}^{\min(n_i,\,n_j)}
  \frac{\binom{n_i}{x}\binom{N-n_i}{n_j-x}}{\binom{N}{n_j}},
\end{equation}
which is the one-sided Fisher's exact test for the $2\times 2$ table. This approach follows the procedure of statistically validated networks \cite{tumminello2011statistically}. Unlike the Wald test, it is exact and remains defined when a cell of the table is zero.

\subsection{Multiple-hypothesis correction}

In both approaches, the false discovery rate was controlled with the Benjamini--Hochberg (BH) procedure \cite{benjamini1995controlling} at $\alpha = 0.01$. The $p$-values are sorted in increasing order, $p_{(1)} \le \dots \le p_{(m)}$, and all pairs up to the largest rank $k$ such that $p_{(k)} \le k\alpha/m$ are validated. The number of tests $m$ was set equal to the number of links in the projected network for the threshold considered (Section~\ref{sec:threshold}). Under approach A, pairs with a zero cell are counted in $m$ but cannot be validated. A link that passes the BH procedure is called a validated link. The resulting networks are called statistically validated networks (SVNs).

\subsection{Co-occurrence threshold}
\label{sec:threshold}

To study how the minimum co-occurrence affects the networks, and to compare the patient-level datasets with the censored Austrian data, we applied a threshold $t$ and tested only pairs with $a > t$. The value of $m$ was recalculated for each $t$. We varied $t$ from 0 to 30. Two values are reported in detail: $t=0$ ($a \ge 1$, single-occurrence resolution), available only for DARE and MIMIC-IV; and $t=5$ ($a \ge 6$), available for all three datasets and matching the censoring of the Austrian tables.

\subsection{Network construction and comparison}

For each combination of dataset, approach and threshold, the SVN has the ICD codes with at least one validated link as nodes and the validated pairs as undirected links. We characterised each SVN by the number of nodes and the share of the dataset's ICD codes they represent (disease coverage); the number of links; the number of connected components; the number of nodes in the largest, second-largest and third-largest connected components; and the smallest validated odds ratio, as an indicator of the smallest effect.

To compare the two approaches, for each dataset and threshold we computed the number of links validated by both approaches, by OR only and by H only, together with the Jaccard similarity of the two link sets,
\begin{equation}
  J = \frac{|L_{\mathrm{OR}} \cap L_{\mathrm{H}}|}{|L_{\mathrm{OR}} \cup L_{\mathrm{H}}|}.
\end{equation}
For links validated by only one approach, we examined the distribution of the co-occurrence $a$ and the presence of zero cells. Finally, we identified pairs of codes whose joint occurrence is imposed by the classification rules of ICD-9 and ICD-10, such as manifestation codes that must be paired with an aetiology code.

\subsection{Statistically validated networks and software}

Statistically validated network for $a \ge 1$ and $a \ge 6$ are accessible as .html interactive plots at the following \href{https://github.com/alessandrocatalano98-maker/Building-comorbidity-networks-using-prevalence-preserving-null-models}{GitHub webpage }. The files permit to navigate the comorbidity networks with details about metadata (ICD code, disease description and category) and allowing the user to search and select a specific disease highlighting its first neighbors. The whole network edgelist can be exported as a .csv file, the same holds for the first neighbors of a selected node.



\section{Results}

\subsection{Dataset characteristics and prevalence resolution}

The three datasets differ in size, coverage and level of detail (Table~\ref{tab:datasets}). In DARE, the 60--69 cohort includes 2765 patients and 439 three-character ICD-9 codes, with 11,943 patient--disease links. MIMIC-IV includes 6483 patients and 787 ICD-10 codes, with 62,407 patient--disease links. The Austrian dataset includes 154,211 patients and 710 ICD-10 codes, with no patient-level information. The average number of distinct diagnoses per patient is 4.3 in DARE and 9.6 in MIMIC-IV. The projected networks contain 11,797 links in DARE and 55,953 in MIMIC-IV at $a \ge 1$ (12.3\% and 18.1\% of all possible pairs), and 22,478 links in the Austrian dataset at $a \ge 6$ (8.9\%).

\begin{table}[ht]
  \centering
  \caption{Summary statistics of the set of data investigated in our study. In all cases cohort is obtained by setting patient age in the 60 to 69 interval independently of their sex. For DARE and Emergency Department MIMIC-IV we have access to the bipartite matrix patient-disease, for the Austrian dataset we have access to the contingency tables with co-occurrence a greater than 5.}
  \label{tab:datasets}
  \begin{tabular}{lccrrrrcc}
    \toprule
    Dataset & Year & Lookback & Number & Number & Bipartite & Projected & Minimum & Code \\
    ~ & ~ & time & of ICD & of patients & links & links & co-occ. & ~ \\
    
    \midrule
    DARE      &  2024 & 10 & 439 &   2765 & 11943 &  11797 & 1 & ICD-9  \\
    MIMIC-IV  & 2019 & 10 & 787 &   6483 & 62407 & 55953 & 1 & ICD-10 \\
    Austrian  &  2014 & 2 & 710 & 154211 &    NA &  22478 & 6 & ICD-10 \\
    \bottomrule
  \end{tabular}
\end{table}

\begin{figure}[htbp]
\centering
\includegraphics[width=\linewidth]{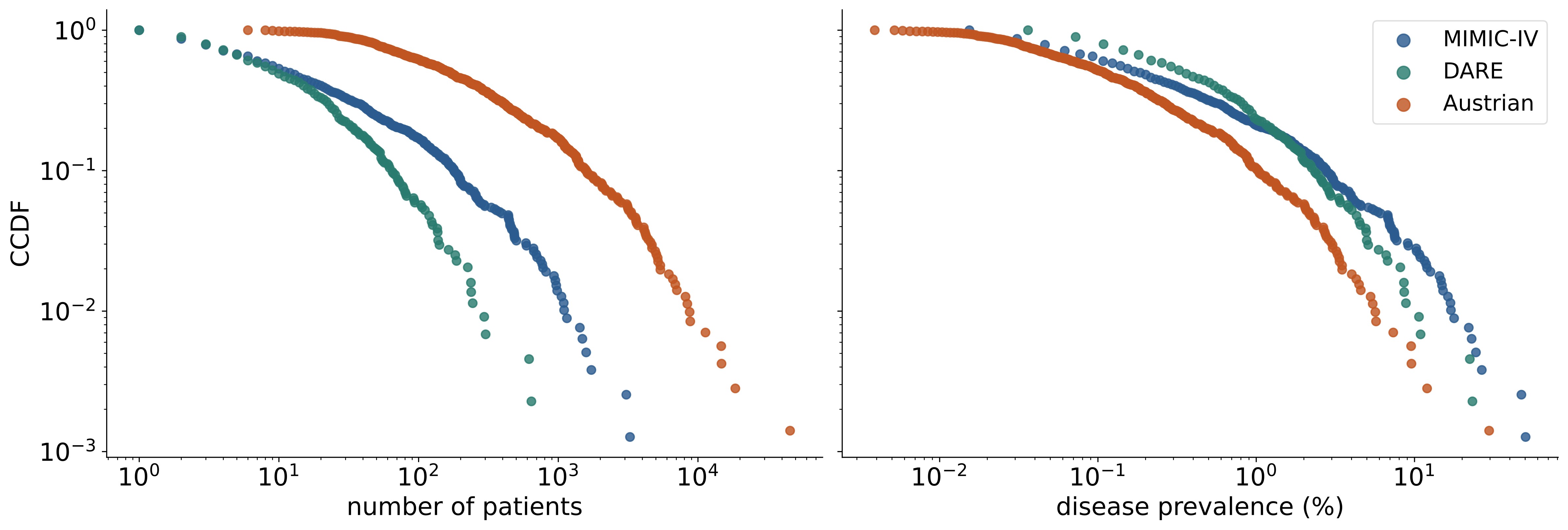}

\caption{ {\bf Complementary cumulative distribution function} as a function of the number of patients for each disease in the bipartite  comorbidity network (left panel). The same information is shown as disease prevalence by normalizing the number of patients of each disease  to the total number of patients (right panel) for the three datasets: DARE (green symbol), MIMIC-IV (blue symbol), and Austrian (red symbol). Both axes are logarithmic.}\label{fig:ccdf}
\end{figure}

Figure~\ref{fig:ccdf} shows the complementary cumulative distributions as a function of the number of patients affected by a given disease (left) and disease prevalence (right). In all three datasets the distributions are broad and span several orders of magnitude. The datasets differ mainly in where the distributions are cut off at the low end. In DARE and MIMIC-IV, diseases are observed down to a single patient, so the lowest relative prevalences are $1/N$: 0.036\% and 0.015\%. In the Austrian dataset, the absolute counts start at about the censoring threshold; because the population is large, however, the lowest relative prevalence is about 0.004\%, an order of magnitude below the patient-level datasets. The two kinds of data therefore limit the coverage of rare diseases in complementary ways. The aggregated population data reach lower relative prevalences but lose everything below six absolute co-occurrences, whereas the hospital data keep single occurrences but cannot resolve prevalences below about $1/N$.

\par
\subsection{Comparing the approaches at a common threshold ($a \ge 6$)}

Table~\ref{tab:svn6} reports the SVNs obtained with a minimum co-occurrence of six in all datasets. The OR approach validates slightly more links than the hypergeometric approach in every dataset: 583 vs 516 in DARE (+13\%), 4713 vs 3939 in MIMIC-IV (+20\%), and 10,588 vs 9635 in the Austrian dataset (+10\%). The number of nodes is almost the same for the two approaches. Disease coverage depends far more on the dataset than on the approach: the SVNs include 38\% of the ICD codes of DARE (167 and 166 of 439), 45--47\% of MIMIC-IV (373 and 356 of 787), and about 90\% of the Austrian dataset (644 and 636 of 710). The MIMIC-IV and Austrian SVNs form a single connected component with both approaches, whereas the DARE SVNs split into 5 (OR) and 7 (H) components, with the largest containing 158 and 151 nodes.

\begin{table}[ht]
  \centering
  \caption{Summary statistics of the statistically validated networks obtained for the investigated 60-69 cohort of DARE, MIMIC-IV and Austrian datasets with two different methods: Odds ratio (OR) and Hypergeometric (H). In the results shown here, the datasets are pre-processed so that the minimum number of co-occurrence of diseases is set to six for all datasets. ICD LCC shows the number of ICD nodes of the largest connected component of the comorbidity validated network. ICD SLCC and ICD TLCC are the number of ICD nodes for the second largest and the third largest connected component respectively. \# CC reports the number of components of the SVN. ICD codes are level 3 ICD-9 for DARE and ICD-10 for MIMIC-IV and Austrian datasets.}
  \label{tab:svn6}
  \begin{tabular}{lcccccc}
    \toprule
    DARE & ~ & ~ & ~ & ~ & ~ & ~ \\
    \midrule
    Method & \# ICD & \# Links & \# CC & ICD LCC & ICD SLCC & ICD TLCC \\
    \hline
    OR & 167 & 583 & 5 & 158 & 3 & 2 \\
    H  & 166 & 516 & 7 & 151 & 4 & 3 \\
    \hline
    MIMIC-IV & ~ & ~ \\
    \midrule
    Method & \# ICD & \# Links & \# CC & ICD LCC & ICD SLCC & ICD TLCC \\
    \hline
    OR & 373 & 4713 & 1 & 373 & -- & -- \\
    H  & 356 & 3939 & 1 & 356 & -- & -- \\
    \hline
    AUSTRIAN & ~ & ~ \\
    \midrule
    Method & \# ICD & \# Links & \# CC & ICD LCC & ICD SLCC & ICD TLCC \\
    \hline
    OR      &  644 & 10588 & 1 & 644 & -- & -- \\
    H  & 636 & 9635 & 1 & 636 & -- & -- \\
    \bottomrule
  \end{tabular}
\end{table}

The two link sets overlap to a large extent (Table~\ref{tab:overlap}). In every dataset, virtually all links validated by the hypergeometric test are also validated by the OR approach: 515 of 516 in DARE, 3934 of 3939 in MIMIC-IV and 9631 of 9635 in the Austrian dataset. In practice, the H-validated network is therefore a subnetwork of the OR-validated one. The links validated only by OR make up 11.7\%, 16.5\% and 9.0\% of the OR networks, and the Jaccard similarity is 0.88, 0.83 and 0.91.

\begin{table}[ht]
\centering
\caption{Overlap between the links validated by the odds ratio (OR) and hypergeometric (H) approaches. ``Common'': links validated by both approaches; ``OR only'' and ``H only'': links validated by one approach only. $J$ is the Jaccard similarity of the two link sets.}
\label{tab:overlap}
\resizebox{\textwidth}{!}{%
\begin{tabular}{llrrrrrrrr}
\toprule
Threshold & Dataset & OR & H & Common & OR only & H only & Common/H & OR only/OR & $J$ \\
\midrule
$a \ge 6$ & DARE     &   583 &  516 &  515 &   68 &  1 & 99.8\%  & 11.7\% & 0.88 \\
          & MIMIC-IV &  4713 & 3939 & 3934 &  779 &  5 & 99.9\%  & 16.5\% & 0.83 \\
          & Austrian & 10588 & 9635 & 9631 &  957 &  4 & 99.96\% &  9.0\% & 0.91 \\
\midrule
$a \ge 1$ & DARE     &  1865 &  523 &  512 & 1353 & 11 & 97.9\%  & 72.5\% & 0.27 \\
          & MIMIC-IV &  9326 & 3628 & 3580 & 5746 & 48 & 98.7\%  & 61.6\% & 0.38 \\
\bottomrule
\end{tabular}}
\end{table}

\begin{figure}[htbp]
\centering
\includegraphics[width=\linewidth]{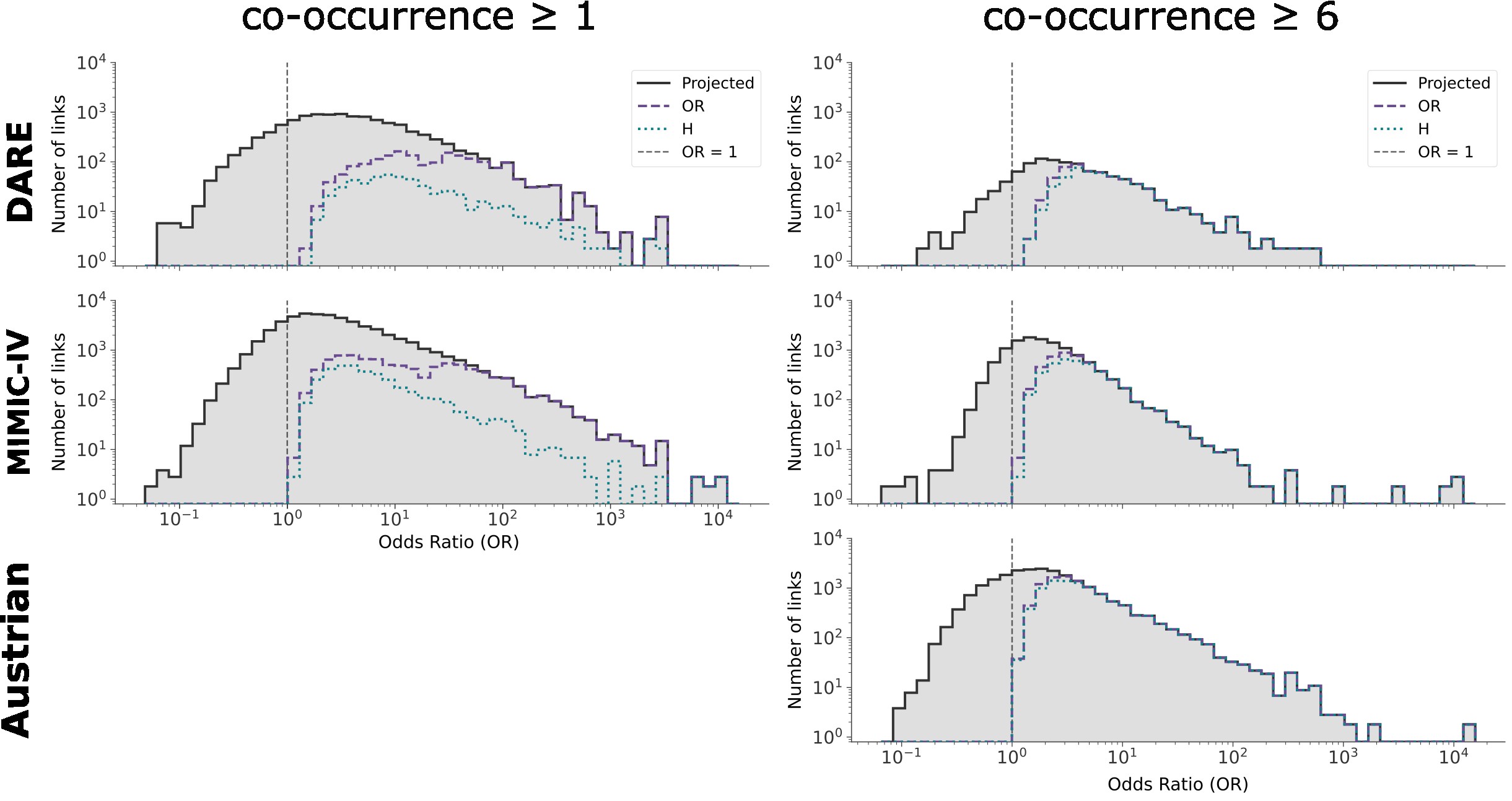}

\caption{ {\bf Odds ratio distribution of links in projected and statistically validated comorbidity networks.}  Each histogram counts the links in a network by their odds ratio (OR) between the two diseases they connect. The OR axis uses logarithmic bins, and both axes are on log scales. The right panels show the DARE dataset (top), MIMIC-IV (middle) and the Austrian dataset (bottom) for the case $a \ge 6$. The left panels show the DARE dataset (top) and MIMIC-IV (middle) for the case $a \ge 1$ (data are not available for computing the distribution of the Austrian dataset for $a \ge 1$). In every panel, the gray histogram is the projected (unvalidated) disease–disease network. The colored histograms are the statistically validated networks (SVNs) produced by the two validation methods: OR-based (violet histogram), and hypergeometric (teal histogram). All tests use a false discovery rate correction at $\alpha = 0.01$. The dashed vertical line marks OR = 1. Validated links fall entirely at $\mathrm{OR}>1$, meaning the validation keeps over-expressed comorbidities and removes the many weak or under-expressed co-occurrences in the projected network.}\label{fig:ordist}
\end{figure}

The distribution of the odds ratio of validated links (Figure~\ref{fig:ordist}a) shows where the two approaches differ. For large odds ratios, the OR- and H-validated distributions coincide with each other and with the projected network, so practically every strongly associated pair is validated by both approaches. The links validated only by OR lie at moderate odds ratios ($\mathrm{OR} \approx 1.5$--$10$). The smallest validated OR decreases with dataset size: 1.470 in DARE, 1.176 in MIMIC-IV and 1.134 in the Austrian dataset. This reflects the greater statistical power of larger cohorts. The difference between MIMIC-IV and the Austrian dataset is modest, however, considering that the Austrian cohort is 24 times larger.

\subsection{Single-occurrence resolution ($a \ge 1$): the two approaches diverge}

When pairs with any co-occurrence are tested, which is possible only for DARE and MIMIC-IV, the two approaches behave very differently (Table~\ref{tab:svn1}). With the OR approach, the number of validated links rises from 583 to 1865 in DARE and from 4713 to 9326 in MIMIC-IV, and the SVNs cover 89\% (DARE) and 86\% (MIMIC-IV) of the ICD codes in a single connected component. With the H approach, the number of validated links stays almost the same in DARE (516 to 523) and falls in MIMIC-IV (3939 to 3628). Coverage increases to 54\% and 66\%, and the networks fragment into 10 and 21 connected components, although the largest component still contains most of the nodes (204 of 235 in DARE and 475 of 519 in MIMIC-IV).

\begin{table}[ht]
  \centering
  \caption{Summary statistics of the statistically validated networks obtained for the investigated 60-69 cohort of DARE, MIMIC-IV datasets with two different methods: Odds ratio (OR) and Hypergeometric (H). In the results shown here, the datasets have minimum number of co-occurrence of diseases set to one. ICD LCC shows the number of ICD nodes of the largest connected component of the comorbidity validated network. ICD SLCC and ICD TLCC are the number of ICD nodes for the second largest and the third largest connected component respectively. \# CC reports the number of components of the SVN.}
  \label{tab:svn1}
  \begin{tabular}{lcccccc}
    \toprule
    DARE & ~ & ~ & ~ & ~ & ~ & ~ \\
    \midrule
    Method & \# ICD & \# Links & \# CC & ICD LCC & ICD SLCC & ICD TLCC \\
    \hline
    OR      &  392 & 1865 & 1 & 392 & -- & -- \\
    H  & 235 & 523 & 10 & 204 & 5 & 5 \\
    \hline
    MIMIC-IV & ~ & ~ \\
    \midrule
    Method & \# ICD & \# Links & \# CC & ICD LCC & ICD SLCC & ICD TLCC \\
    \hline
    OR      &  678 & 9326 & 1 & 678 & -- & -- \\
    H  & 519 & 3628 & 21 & 475 & 3 & 3 \\
    \bottomrule
  \end{tabular}
\end{table}

The H network is still almost entirely contained in the OR network: 512 of 523 links in DARE and 3580 of 3628 in MIMIC-IV are also OR-validated (Table~\ref{tab:overlap}). However, most OR-validated links are no longer validated by the hypergeometric test (72.5\% in DARE and 61.6\% in MIMIC-IV), and the Jaccard similarity falls to 0.27 and 0.38.

Figure~\ref{fig:ordist}b shows where the additional OR links sit. Above $\mathrm{OR} \approx 30$--$50$, the distribution of OR-validated links coincides almost exactly with that of the projected network: nearly every pair with a large odds ratio is validated by the OR approach, while the H approach validates only a minority of these pairs. The co-occurrence of these links explains the difference. In DARE, of the 1353 links validated only by OR, 48.3\% have $a=1$ and 91.0\% have $a \le 5$. In MIMIC-IV, of the 5746 OR-only links, 47.2\% have $a=1$, 80.2\% have $a \le 5$ and 91.1\% have $a \le 11$.

The mechanism is the following. When $a$ is small ($\approx 1$), the standard error of $\ln \mathrm{OR}$ stays of order one, while for rare diseases the odds ratio grows approximately as $N/(n_i n_j)$. The Wald statistic is therefore driven by how large the odds ratio is rather than by how many patients support it. For example, take two diseases in DARE, each recorded in two patients, who share one patient ($a=b=c=1$, $d=2762$). The OR is about 2762 and $z \approx 4.6$, so the Wald test validates the pair, whereas the exact hypergeometric $p$-value is about $1.4\times10^{-3}$, which does not survive the BH correction. The extra links gained by the OR approach at single-occurrence resolution are therefore concentrated in the low-count regime. That is where the normal approximation behind the Wald test is least reliable, and it is also the regime that the Austrian dataset excludes by construction. At $a \ge 1$, the smallest validated OR increases slightly compared with $a \ge 6$ (1.566 in DARE and 1.243 in MIMIC-IV), because the larger number of tests makes the BH threshold stricter.

\subsection{How the co-occurrence threshold interacts with the multiple-testing correction}

\begin{figure}[htbp]
\centering
\includegraphics[width=9.5cm]{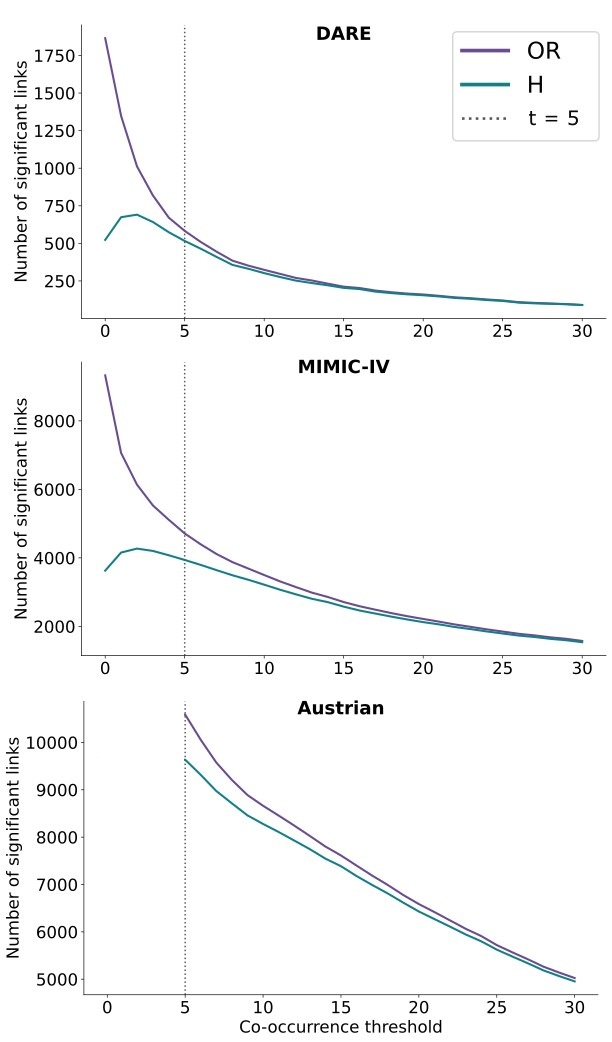}

\caption{ {\bf Number of validated links as a function of the threshold $t$ controlling $a > t$}. The two curves show results obtained for the OR (violet line) and H (green line) methods for DARE (top panel), MIMIC-IV (middle), and Austrian (bottom). For DARE and MIMIC-IV results start from $t=0$ whereas for Austrian dataset results start from $t=5$. With the OR approach, the number of validated links decreases monotonically with $t$ in all three datasets, and falls steeply between $t=0$ and $t=5$ in DARE and MIMIC-IV. With the H approach in the patient-level datasets, the number of links first increases, reaching its maximum at $t=2$ (691 links) in DARE and at $t=2$ (4271 links) in MIMIC-IV, and then decreases monotonically.}\label{fig:threshold}
\end{figure}

Figure~\ref{fig:threshold} shows the number of validated links as a function of the threshold $t$ ($a > t$). With the OR approach, the number of validated links decreases monotonically with $t$ in all three datasets, and falls steeply between $t=0$ and $t=5$ in DARE and MIMIC-IV. With the H approach in the patient-level datasets, the number of links first increases, reaching its maximum at $t=2$ (691 links) in DARE and at $t=2$ (4271 links) in MIMIC-IV), and only then decreases. Pairs with one or two co-occurrences are rarely validated by the exact test, so removing them barely reduces the number of validated links. It does, however, reduce the number of tests $m$ and therefore makes the BH threshold less strict. As $t$ increases, the two curves converge. In DARE and MIMIC-IV they practically coincide above $t \approx 15$--$20$. In the Austrian dataset the gap narrows steadily (10,588 vs 9635 links at $t=5$ and 5024 vs 4953 at $t=30$). The choice of indicator therefore matters mainly in the low-count regime, and the co-occurrence threshold affects the results both by excluding pairs and by changing the number of tests in the multiple-testing correction.

The BH effect also explains why the shared core of the two approaches shrinks slightly in MIMIC-IV when the threshold is lowered, from 3934 shared links at $a \ge 6$ to 3580 at $a \ge 1$. It also explains why, in DARE, the H network at $a \ge 1$ has almost the same number of links as at $a \ge 6$ but many more nodes (235 vs 166). Lowering the threshold replaces some higher-count links with low-count links between rare diseases, which fall in small components.

\subsection{Links validated only by the hypergeometric test and links imposed by coding rules}

Links validated only by the hypergeometric test are few in all cases (Table~\ref{tab:overlap}): 1, 5 and 4 at $a \ge 6$ (DARE, MIMIC-IV, Austrian), and 11 and 48 at $a \ge 1$ (DARE, MIMIC-IV). In the MIMIC-IV dataset almost all links only present in H have small co-occurrence: the median is $a=2$ and in 47 of them, the contingency table contains a zero cell. A few H-only links, however, have large co-occurrence. When examined, some of these turn out to be pairs whose joint occurrence is imposed by the coding rules (Table~\ref{tab:coding}).


\begin{table}[ht]
\centering
\caption{Disease pairs whose joint occurrence is imposed by coding rules. $a$, $b$, $c$, $d$ are the cells of the contingency table (Section 2.3). For pairs with a zero cell the odds ratio is undefined and the pair cannot be validated by the Wald test.}
\label{tab:coding}
\resizebox{\textwidth}{!}{%
\begin{tabular}{lllrrrrrl}
\toprule
Dataset & Pair & Coding rule & $a$ & $b$ & $c$ & $d$ & OR & Validated by \\
\midrule
Austrian & F00--G30 & ICD-10 asterisk F00 requires dagger G30 & 244 & 0 & 107 & 153860 & undefined & H only \\
MIMIC-IV & I13--N18 & ICD-10: additional N18 code for CKD stage & 199 & 0 & 466 & 5818 & undefined & H only \\
MIMIC-IV & I12--N18 & ICD-10: additional N18 code for CKD stage & 395 & 1 & 270 & 5817 & $\approx 8500$ & OR and H \\
DARE     & 517--710 & ICD-9: code first underlying disease & 10 & 0 & 52 & 2703 & undefined & H only \\
DARE     & 403--585 & ICD-9: additional code for CKD stage & 2 & 0 & 181 & 2582 & undefined & neither \\
\bottomrule
\end{tabular}}
\end{table}

In the Austrian dataset, every patient coded with F00 (dementia in Alzheimer's disease) also carries G30 (Alzheimer's disease) ($a=244$, $b=0$). In ICD-10, F00 is an asterisk (manifestation) code that must be paired with the dagger (aetiology) code G30. In MIMIC-IV, every patient coded with I13 (hypertensive heart and chronic kidney disease) also carries N18 (chronic kidney disease) ($a=199$, $b=0$); ICD-10 instructs coders to add an N18 code to specify the stage of chronic kidney disease whenever I13 is used. In DARE, the only H-only link at $a \ge 6$ is 517--710 ($a=10$, $b=0$): every patient coded with 517 (lung involvement in conditions classified elsewhere) also carries 710 (diffuse diseases of connective tissue). In ICD-9, 517 is a manifestation code that must follow the code of the underlying disease. In all three cases the zero cell makes the odds ratio undefined, so the pair is never validated by the OR approach, while the hypergeometric test validates it with a very small $p$-value.

This exclusion by the OR approach depends on there being no exceptions at all. In MIMIC-IV, the pair I12--N18 (hypertensive chronic kidney disease and chronic kidney disease) follows the same coding rule as I13--N18, but one patient is coded with I12 without N18 ($a=395$, $b=1$, $c=270$, $d=5817$). The contingency table is then finite, and the pair is validated by the OR approach with $\mathrm{OR} \approx 8500$, one of the largest values in the network. Coding practice also differs between countries. In DARE, the ICD-9 combination code for hypertensive chronic kidney disease (403) appears in only two patients, both also coded with chronic kidney disease (585, $n=183$). This suggests that the two conditions are usually recorded separately rather than with the combination code.


\section{Discussion}

\subsection{Summary of findings}

We compared two approaches to building statistically validated comorbidity networks, the odds ratio validated with a Wald test and the co-occurrence validated with a hypergeometric test, and applied both to the 60--69 age cohort of three datasets that differ in size, coverage and level of detail. Four findings stand out. First, when only pairs with at least six co-occurrences are considered, the two approaches largely agree, and the hypergeometric network is almost entirely contained in the odds ratio network. Second, when the analysis goes down to single co-occurrences, the approaches diverge sharply: most of the additional links validated by the odds ratio approach are supported by one or a few patients. Third, the co-occurrence threshold affects the networks in two ways, by excluding pairs and by changing the number of tests in the multiple-testing correction. Fourth, some links are imposed by the coding rules of the classification systems, and the two approaches treat them in opposite ways. Alongside these methodological effects, the size and level of detail of each dataset set limits that no choice of method can overcome, on the smallest detectable effect, on the share of diseases that can enter the network and on its connectivity.

\subsection{Asymptotic versus exact validation}

The difference between the two approaches is better understood as a difference between asymptotic and exact inference than between two measures of comorbidity. Fisher's exact test, which gives the hypergeometric $p$-value, is the exact conditional test of the null hypothesis $\mathrm{OR}=1$ for a $2\times2$ table \cite{agresti2013categorical}, whereas the Wald test approximates the same null hypothesis with a normal distribution for $\ln \mathrm{OR}$. The two tests should therefore agree when counts are large, and our results confirm this: above a co-occurrence of about 15--20, the numbers of links validated by the two approaches practically coincide (Figure~\ref{fig:threshold}).

When counts are small, the normal approximation fails in a specific way. The standard error of $\ln \mathrm{OR}$ stays of order one, while the odds ratio of a pair of rare diseases sharing even one patient grows roughly as $N/(n_i n_j)$. A large odds ratio can thus produce a significant Wald statistic regardless of how many patients support it. In DARE and MIMIC-IV, almost half of the links validated only by the odds ratio approach rest on a single patient, and 80--91\% on at most five. In other words, the extra coverage obtained by the OR approach at single-occurrence resolution consists mostly of links that a different sample of patients would very likely not reproduce. This echoes the observation of \cite{hidalgo2009dynamic} that the relative risk overestimates associations involving rare diseases; our results show that the same bias affects the odds ratio when it is validated with an asymptotic test.

A practical consequence follows. The odds ratio remains a useful measure of the strength of an association, and nothing prevents it from being reported as the link weight. Validation, however, should rely on an exact test, or at least on a minimum number of supporting patients, whenever low counts are included. \cite{fotouhi2018statistical} reached a similar conclusion, showing that the choice of statistical method changes the network obtained from the same inpatient data; our analysis locates where those differences arise.

\subsection{The co-occurrence threshold is not a neutral choice}

A minimum co-occurrence is often imposed to remove unreliable pairs or, as in the Austrian data, to protect privacy. Our results show that this threshold acts in two ways. The obvious effect is that it removes pairs, which also explains why the two approaches agree at $a \ge 6$: the threshold excludes exactly the regime in which they disagree. The less obvious effect is that it changes the number of tests in the multiple-testing correction. Since the BH threshold depends on $m$, removing pairs that could almost never pass the exact test makes the correction less strict. This is why the number of H-validated links in DARE and MIMIC-IV increases between $t=0$ and $t=XX$ before decreasing (Figure~\ref{fig:threshold}), and why the smallest validated odds ratio is higher at $a \ge 1$ than at $a \ge 6$. The threshold, the definition of $m$ and the choice of test are therefore interdependent, and results obtained with different thresholds cannot be compared without accounting for this interaction. Comorbidity network studies should report the threshold and the number of tests explicitly, and ideally show how the network changes across a range of thresholds, as in Figure~\ref{fig:threshold}.

\subsection{Limits imposed by the data}

Whatever the method, each dataset determines which comorbidities can be observed at all. Its size limits the smallest relative prevalence that can be resolved (about $1/N$ in patient-level data) and the smallest detectable effect: the smallest validated odds ratio decreases from 1.470 in DARE to 1.176 in MIMIC-IV and 1.134 in the Austrian dataset. At a common threshold, the share of ICD codes that enter the network rises from 38\% in DARE to about 47\% in MIMIC-IV and about 90\% in the Austrian dataset, and only the two larger datasets give a single connected network. A comorbidity network built from a single mid-sized hospital is therefore not a smaller copy of the population network, but a partial view in which many diseases, and the links between them, cannot appear.

Size is not the whole story, however. Although the Austrian cohort is 24 times larger than the MIMIC-IV cohort, its smallest validated odds ratio is only slightly lower. Its size is offset by a lookback window of two years instead of ten, by a larger number of tests and, plausibly, by differences in coding intensity: MIMIC-IV records 9.6 distinct diagnoses per patient, against 4.3 in DARE, which points to large differences in coding practice between institutions and countries.

Aggregated and patient-level data offer complementary advantages and drawbacks. Aggregated population data reach lower relative prevalences and avoid the selection and referral biases of single institutions, but they fix the observation window and stratification and suppress small counts; with sex-stratified suppression, they also make pooled counts lower bounds for pairs reported in one sex only. Patient-level data allow any window, stratification and threshold, including single occurrences, but they reflect the catchment area, specialty mix and coding practices of one hospital. Paradoxically, the censoring of the aggregated data makes them less sensitive to the choice of method, because it removes the low-count regime in which the methods diverge. The flexibility of patient-level data, by contrast, comes with the responsibility of choosing a method that can handle low counts.

\subsection{Links imposed by coding rules}

The H-only links with the largest co-occurrence (F00--G30 in the Austrian dataset, I13--N18 in MIMIC-IV) and the single H-only link in DARE at $a \ge 6$ (517--710) share one feature: one of the two codes is always recorded together with the other ($b=0$). In each case the joint occurrence follows from a coding rule rather than from an empirical association. ICD-10 requires the asterisk code F00 (dementia in Alzheimer's disease) to be paired with the dagger code G30 (Alzheimer's disease); ICD-10 instructs coders to add an N18 code for the stage of chronic kidney disease whenever I13 is used; and the ICD-9 manifestation code 517 (lung involvement in conditions classified elsewhere) must follow the code of the underlying connective tissue disease (710). Because the contingency table contains a zero cell, these pairs are never validated by the odds ratio approach, whereas the hypergeometric test validates them with very small $p$-values. Neither outcome reflects a deliberate modelling choice.

The exclusion by the odds ratio approach also depends on there being no exceptions at all. The pair I12--N18 in MIMIC-IV, governed by the same rule as I13--N18, contains a single patient with I12 but no N18 code, and is consequently validated by the OR approach with $\mathrm{OR}\approx 8500$, among the largest values in the network. Coding conventions also differ between countries. In DARE, the combination code for hypertensive chronic kidney disease (403) appears in only two patients, whereas chronic kidney disease (585) is coded in 183, which suggests that Italian coders usually record the two conditions separately. The same clinical association can therefore be definitional in one dataset and empirical in another.

\subsection{Implications for network physiology}

From a network physiology perspective, a comorbidity link is of interest as an indirect trace of interaction between physiological systems \cite{bashan2012network,ivanov2021new}. Our results qualify this reading in three ways.

First, the core of the comorbidity network is robust to the choice of method, whereas its periphery is not. At single-occurrence resolution, the H networks of DARE and MIMIC-IV split into several connected components, while the corresponding OR networks form a single component. The fragmentation, however, concerns only a small fraction of the diseases: the largest connected component of the H networks still contains 204 of 235 nodes (87\%) in DARE and 475 of 519 nodes (92\%) in MIMIC-IV, so the large-scale organisation of the network is preserved under both approaches. The small components are not random collections of codes. In DARE, the three five-node components group malignant, benign and uncertain-behaviour neoplasms of the larynx, hypopharynx and other head and neck sites (ICD-9 148, 161, 195, 212, 235); lymphoid malignancies together with disorders of the immune mechanism (200, 201, 202, 204, 279); and chronic diseases of the nose, paranasal sinuses and tonsils (470, 471, 473, 474, 478). The four-node component contains joint and musculoskeletal disorders (715, 717, 726, 732). In MIMIC-IV, one of the three-node components groups malignant neoplasms of the tonsil, oropharynx and nasopharynx (ICD-10 C09, C10, C11), mirroring the head and neck cluster found independently in DARE with a different coding system and in a different country.

Most of these components are confined to a single anatomical region and organ system, and they correspond to the case mix of specific clinical specialties: otorhinolaryngology, haematology and orthopaedics. Some of them also reflect the diagnostic history of a single condition rather than co-occurrence of distinct diseases. Over a ten-year lookback window, a laryngeal lesion may be coded in turn as benign, of uncertain behaviour and malignant, and a tumour extending over adjacent sites may be coded at each of them. Under the hypergeometric approach, these modules are statistically well supported internally but have no validated connection to the rest of the network. The OR approach attaches them to the largest component through links that, as shown in Section~3.3, are mostly supported by one or a few patients. The single connected network obtained with the OR approach therefore suggests interactions between these organ-specific modules and the rest of the physiological network that rest on very weak evidence.

Second, coding rules create links between organ systems. All the pairs identified in Section~3.5 link codes from different ICD chapters: mental and behavioural disorders with diseases of the nervous system (F00--G30), circulatory with genitourinary diseases (I12/I13--N18), and respiratory with musculoskeletal and connective tissue diseases (517--710). These are exactly the kind of links that would be read as coupling between organ systems, yet they arise from the structure of the classification rather than from physiology.

Third, the data limit which interactions can be observed at all. When only 38\% of codes enter the network, as in DARE at $a \ge 6$, the absence of a link says little about the absence of an interaction. Moreover, the specialty mix of a hospital shapes the modules that emerge: the organ-specific components found in DARE reflect clinical activities in which the Palermo hospital treats enough patients for co-occurrences to be validated. Inferring interactions between physiological systems from EHR data therefore requires robust validation, explicit handling of coding rules, and reporting of how much of the disease space the data actually cover.

\subsection{Recommendations}

Based on these findings, we suggest the following practices for building comorbidity networks from EHR data:
\begin{enumerate}
  \item Validate links with an exact test (e.g., Fisher's exact or hypergeometric test) when low co-occurrences are included. If an asymptotic test is used, require a minimum number of supporting patients. The odds ratio, with its confidence interval, can still be reported as a measure of effect size.
  \item Report the co-occurrence threshold, the correction for multiple testing and the number of tests, and show how the network changes across a range of thresholds.
  \item Report how much of the disease space the network covers and the smallest detectable effect (e.g., the share of codes included and the smallest validated odds ratio), so that missing links can be interpreted.
  \item Identify code pairs linked by classification rules (dagger--asterisk pairs, ``use additional code'' or ``code first'' instructions, combination codes) and handle them explicitly, for example by merging, removing or flagging them.
  \item Describe the level of detail of the data: aggregated or patient-level, censoring rules, stratification, observation window, coding system and level, and diagnoses per patient.
  \item When comparing networks across datasets, harmonise thresholds, code levels and observation windows as far as possible, and state the differences that remain.
\end{enumerate}

\subsection{Considerations and future work}

Working with health data from different sources naturally brings practical constraints that affect how a study is designed and how networks are built. We focused on one age group (60-69 years) with both sexes combined for two reasons: first, because many disease pairs were observed in a single patient, splitting by sex would have removed or masked the low-count cases central to our analysis; second, because this is a methodological study, further stratifying by sex would not have improved our understanding of the underlying statistical behavior. While such stratification is essential when the goal is to compare populations or clinical subgroups, extending the analysis to separate sexes and other age groups remains a clear next step. Likewise, the datasets differ in lookback window (two years for the aggregated Austrian tables, set by how the data are published, versus ten years for DARE and MIMIC-IV) and in coding systems (ICD-9 in DARE, and ICD-10 in the other two). In this work, we kept the original codes without converting between ICD-9 and ICD-10 because our goal is to study the statistical methods rather than compare specific disease pairs across datasets. Using harmonized ICD codes would be a useful follow-up. All three datasets only include hospital stays, so conditions treated mainly in outpatient or primary care appear less often, and the two patient-level datasets come from single hospitals with their own local patient populations.
Among these future work directions, patient heterogeneity is the most important one. Both tests we compared assume that every patient is equally likely to have any disease, but patients differ widely in how many diagnoses they receive. Patients with many diagnoses generate far more co-occurrences and can produce significant links simply because they have more diagnoses overall, rather than because of a specific genuine association between two diseases. Some studies \cite{strona2014fast,saracco2015randomizing,neal2021comparing,cimini2022meta,catalano2026null} show that heterogeneity in both layers, here disease prevalence and patient multimorbidity, strongly affects which links are statistically significant and calls for tailored null models that also keep each patient's number of diagnoses fixed. We will investigate the role of patient's heterogeneity in an upcoming paper.

\section{Conclusions}

Comorbidity networks built from EHR data depend not only on the epidemiology of the population studied but also on the method used to validate links and on the properties of the dataset. The odds ratio and hypergeometric approaches agree for well-supported pairs, but they diverge sharply when rare co-occurrences are included, and in that regime asymptotic validation of the odds ratio produces many links supported by a single patient. Dataset size, censoring, observation window and coding practices limit which diseases and links can be observed, and classification rules can create links that do not reflect empirical associations. Making these choices and constraints explicit is a precondition for interpreting comorbidity networks as maps of interactions between physiological systems, and for comparing networks across populations and health systems.

\section*{Conflict of Interest Statement}

The authors declare that the research was conducted in the absence of any commercial or financial relationships that could be construed as a potential conflict of interest.

\section*{Author Contributions}

A.C., S.I. contributed equally to this work.
A.C., S.I., and R.N.M. conceived the study, analysed data and results, wrote the manuscript. A.C. and S.I. wrote scripts.

\section*{Funding}
S.I. and R.N.M. acknowledge financial support from the DARE project.

\section*{Acknowledgments}
A.C., S.I., and R.N.M. acknowledge the DARE Project for providing access to proprietary data.


\section*{Data Availability Statement}
The datasets for this study can be found in
\href{https://github.com/elmadervic/Comorbidity-Networks-From-Population-Wide-Health-Data}{Elma Dervic GitHub's page} for Austrian data and on 
\href{https://physionet.org/content/mimiciv/3.1/}{PhysioNet repository} for MIMIC-IV. DARE dataset is proprietary of the DARE project.

\bibliographystyle{Frontiers-Harvard} 
\bibliography{references}


\end{document}